\documentclass{aa}  
\usepackage{natbib}
\bibpunct{(}{)}{;}{a}{}{,} 
\usepackage{blindtext}
\usepackage{comment}
\usepackage{hyperref}
\hypersetup{
    colorlinks=true,
    linkcolor=red,
    filecolor=magenta,      
    urlcolor=cyan,
    citecolor=blue,
    pdftitle={False-positive microlensing free-floating planets},
    pdfpagemode=FullScreen,
    }
\usepackage{graphicx}
\usepackage{txfonts}
\usepackage{lipsum}
\usepackage{subcaption}         
\usepackage{pdflscape}            
\usepackage{placeins}           
\usepackage{setspace}

\begin{document}

   \title{False-positive microlensing free-floating planets}

   \author{Maksymilian Oskar Celiński\inst{1}\corrauth{mo.celinski@student.uw.edu.pl}        
        \and Radosław Poleski\inst{1}}

   \institute{Astronomical Observatory, University of Warsaw, Al. Ujazdowskie 4, 00-478 Warsaw, Poland}

   \date{}

  \abstract
   {Short-timescale stellar variability, particularly stellar flares, can mimic microlensing events. This could lead to false-positive detection of free-floating planets in large-scale photometric surveys.}
   {We aim to systematically investigate the extent to which the stellar flares
   can be misclassified as short-timescale microlensing events to quantify 
   the expected frequency of such false positives.} 
   {We performed a systematic search for stellar flares within the OGLE catalog of rotational variable stars. For each identified flare event, we fitted a point-lens microlensing model incorporating finite-source effects, alongside two distinct empirical stellar flare models. By comparing the goodness-of-fit across these models, we isolated events that are mathematically better described by microlensing and calculated the occurrence rate of such false-positives.}
   {Seven out of 176 flares were convincingly better fitted by the microlensing model than the stellar
   flare model implying that similar phenomenon occurs $0.0144^{+0.0090}_{-0.0065} $ times per year per spotted 
   star. We also estimated masses of these putative planets and found a range comparable to 
    Earth's and Jupiter's.}
   {While the vast majority of stellar flares can be distinguished from
   microlensing events using standard light-curve modeling, a non-negligible 
   fraction remains a source of contamination. The proper recognition of these 
   rare impostors is crucial for accurate derivation of mass function of 
   free-floating planets in current and future high-cadence surveys. }


   \maketitle
   \nolinenumbers

\section{Introduction}

To date, more than 6000 exoplanets, mostly
gravitationally bound to their stellar systems,
have been discovered \citep{nasa}.
Some of the planets are expected to be ejected at the beginning 
of the formation of the planetary system as a result of dynamical interactions 
and other processes \citep{scater, scater2}.
These planets are cold unbound to any star, thus,
hard to detect. Gravitational microlensing \citep{paczynski86} is 
the best method to detect them
\citep{gaudi}.
The first observational evidence for a large population of free-floating planets (FFP) was
presented by \citet{sumi_ffp_2011}.
Based on an excess of short-timescale microlensing events ($t_{\mathrm{E}} \sim 1$--$2\,\mathrm{d}$)
which they found in the MOA-II (Microlensing Observations in Astrophysics) survey, 
they estimated the existence on the order of 1.8 unbound Jupiter-mass objects per main-sequence star.
Those results were in clear tension with
planet-formation theories \citep{ejected_ffp} and surveys of young cluste \citep{SONYC, planets_in_clusters}.
The second estimate of occurrence rate of free-floating planets
was presented by \citet{Mroz17},
which had six times larger sample of microlensing events detected by the 
Optical Gravitational Lensing Experiment (OGLE) and did not confirm this excess constraining 
around 0.25 free-floating Jupiter-mass objects 
per main-sequence star with the 95\% confidence limit.
Their findings also indicated the existence of Earth-mass or super-Earth-mass
free-floating planets.
A recent reanalysis of MOA survey data by \citet{Sumi_2023} also excluded a large 
Jupiter-mass FFP population and  
inferred an occurrence rate of
several (around 21) unbound or on a very wide orbit 
planets per star in our Galaxy
with the vast majority being Earth-mass objects. 
Those findings were consistent with study of KMTNet \citep{kmt_ffp} data.
Furthermore hundreds of them --  with masses down to that of Mars --  should be detected by the Roman Space Telescope \citep{roman_ffp}.

\begin{figure}
    \centering
    \includegraphics[width=\linewidth]{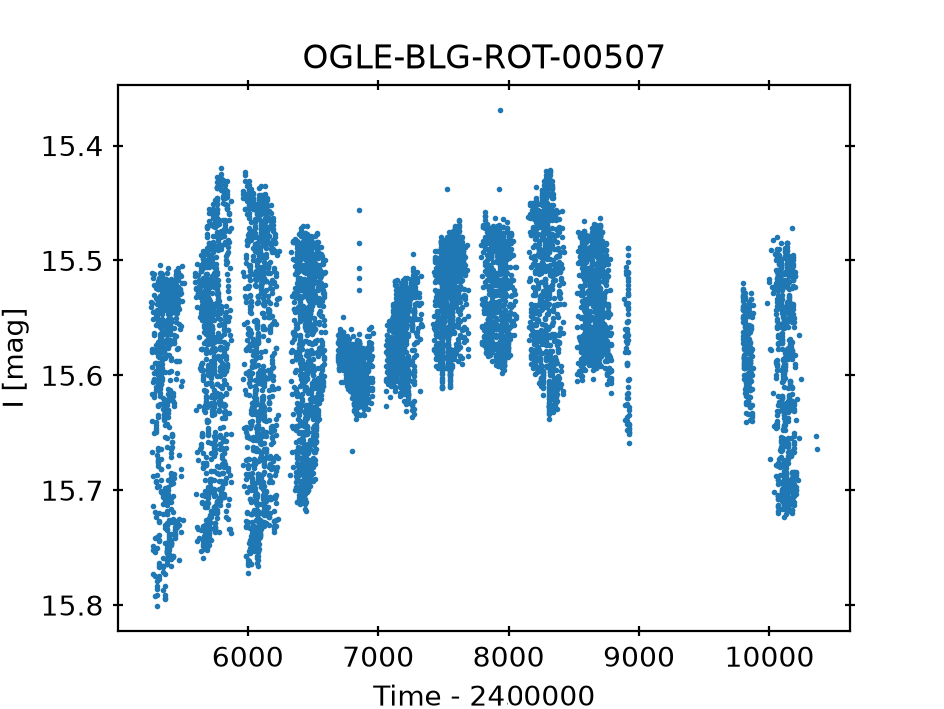}
    \caption{Example lightcurve of a rotational variable star --  OGLE data for years 2010 -- 2024.}
\label{rotuj1}
\end{figure}

\begin{figure}
    \centering
    \includegraphics[width=\linewidth]{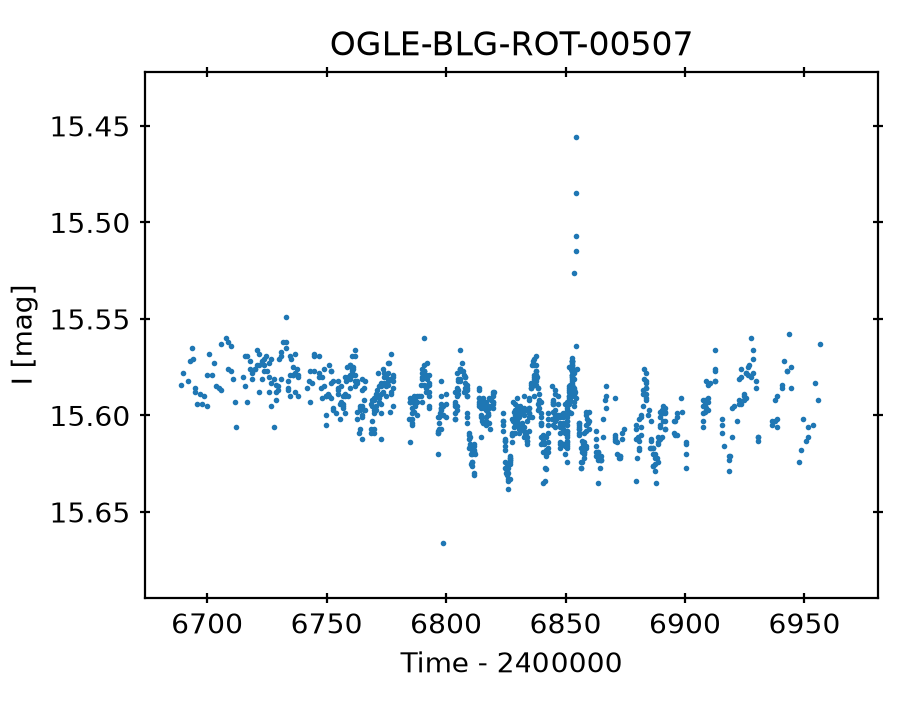}
    \caption{Example lightcurve of a rotational variable star 
    --  one season of observations with a flare.}

\label{rotuj}
\end{figure}

Searching for short timescale microlensing events can be hindered by 
intrinsic photometric variability of stars
caused by rotation and stellar flares.
Solar spots --  regions of lower photospheric
temperature than that of the average surface, driven by localized magnetic fields
--  have been studied
for centuries \citep{schwabe_spots}. Direct observations of spots on other stars are 
almost impossible today, but we can study their impact on the brightness of the stars.
In rotational variable stars, strong magnetic activity produces vast spotted regions.
As the star rotates, the changing visibility of those spots induces periodic
or quasi-periodic variability in the observed light curves \citep{rotating_spots}.
Example rotational variable star's lightcurve is presented in Figs. \ref{rotuj1} and \ref{rotuj}. 

Other signs of magnetic activity of the stars are stellar flares.
They are energetic bursts of electromagnetic radiation that follow a 
sudden magnetic energy release into the stellar atmosphere 
\citep{kowalski2024stellarflares}. 
Stellar flare phenomena are quite common --  \citet{Davenport_2016} found 
flares on $1.9 \%$ of examined stars from the Kepler satellite database --  and can constitute
a major source of variability for sky surveys (e.g., LSST --  
\citealt{hawley2016}). Flares timescale is in the range of 0.1 to 10 days 
\citep{tessflary} and the microlensing event with shortest known Einstein time is 
43 min long \citep{mroz2020_short},
hence, these two effects (combined with a cadence of 10-20 minutes) can
be complicated to discern.

In this work, we focus on how flares on rotational variable stars
can mimic microlensing events of free-floating planets.
We limit our study to this class of objects for two reasons.
First, the most frequent microlensing false positives reported in
the literature to date have been associated with variable stars.
Second, the same magnetic field that drives starspot formation
and rotational variability is also responsible for stellar flares.
For
our analysis, we used the data collected by the OGLE team and
published by \citet{ogle_rot} and \citet{uzupel} which 
consists of lightcurves of 18443 spotted stars.

FFPs were searched for in the high cadence photometry of 
The Transiting Exoplanets Survey Satellite (TESS) mission which observes
$24 ^\circ \times 96 ^\circ$ sectors of the sky for 27.4 days 
with a cadence of 200 s \citep{tess}. 
Although TESS is optimized for detecting transits caused by exoplanets, 
its high-cadence and high-precision observations make this observatory suitable
for detection of short duration events like flares \citep{tessflary} or microlensing.

Such a research was done by \citet{nieudana_ffp} which reported results of a search for gravitational 
microlensing
phenomena in Sector 61 data, which consists of a dataset 
of 1.3 million stars as faint as 15 mag.
They searched for 17 min --  1 day long events using a modified
Box Least Square
algorithm with signal-to-noise ratio higher than 10. 
Only one candidate event --  TIC 107150013 --  passed all the rigorous selection
criteria. This source star is
located at a distance of $3193\pm153$ pc and it lies $5.03 ^{\circ}$
below the Galactic plane with a Galactic longitude of $239.1^{\circ}$. 
The fitted model of the event yielded the Einstein time
of $t_{\mathrm{E}} = 0.074^{+0.002}_{-0.002}$ days and 
finite source parameter $\rho = 4.55^{+0.08}_{-0.07}$, 
which implies the Einstein ring radius of
$\theta_{\mathrm{E}} = 4.1^{+0.4}_{-0.5} \mu \mathrm{as}$, making this a strong candidate for
the terrestrial-mass free-floating planet, 
if the event was caused by microlensing.

As was later pointed out by 
\citet{flaratess} (\citealt{nieudana_ffp} was available before as a preprint),
TIC 107150013 was not caused by microlensing
but was most likely a stellar flare for the
following reasons: 

\begin{itemize}
    \item the source star is located far away from the Galactic center and
Galactic plane, where observing microlensing events
is extremely unlikely,
    \item archival data of the Optical Gravitational Lensing Experiment (OGLE) 
    and the All-Sky Automated Survey for Supernova
indicated that the source star is a rotational variable with 
a low amplitude and a long period,
    \item the light-curve during the event was not smooth (especially on the
    Fig.~5 of \citealt{nieudana_ffp}), which is very unusual for microlensing
    but could be caused by the flickering in stellar eruptive episode.
\end{itemize}

As was also calculated by \citet{flaratess}, the expected number
of flares on the Sector 61 is of a factor of $10^5$ times 
larger than the expected number of free-floating planets. On the 
other hand, if this event was truly a stellar flare, it would be far more
energetic than most flares \citep{nieudana_ffp}.

Similar mistake happened to \citet{M31_PBH} which -- based on a high-cadence
Subaru Hyper Suprime-Cam observations of the Andromeda Galaxy (M31) -- reported
the discovery of 12 candidates for short-timescale gravitational 
microlensing events. 
\citet{M31_PBH} associated these detections with a large population of 
planetary-mass primordial black holes that could correspond up to
entirety of the Milky Way dark matter. However, these results are in clear
tension with previous searches for short timescale microlensing events
toward the Magellanic Clouds \citep{no_bh}. The later reanalysis by 
\citet{M31_debunk} revealed that all events detected by \citet{M31_PBH}
were in fact variable stars (10 were RR Lyrae stars, 1 eclipsing
binary, and 1 unclassified variable star).

Similar effort to distinguish stellar flares from genuine microlensing events
was done by \citet{bennet_ulens}, they modeled
four candidates for 
double-lens events.
They interpreted one
of the events as a large-amplitude M-dwarf flare, mostly because of
very high inferred relative proper motion and source star color corresponding to
an M2-M4 dwarf.

Apart from the papers described above, no 
systematic effort to study the similarities 
between stellar flares and microlensing has yet 
been made.
The only mentions we found are \citet{m31var} about search for variable stars
in the galaxy M31
and \citet{selflens} about self-lensing flares of white dwarfs.

This paper is organized as follows. In Sect. \ref{sec:meth} we describe the flare search 
methodology (which we compare with findings of \citealt{ogle_rot}) and present
the lightcurve modeling with microlensing and two stellar flare models.
We discuss the 
results 
in Sect. \ref{sec:results} --
the inferred frequency of stellar flares mimicking 
microlensing events and estimated the masses derived
with the assumption of microlensing event.
Finally we
summarize our conclusions in 
Sect. \ref{sec:summary}. 

\section{Methodology}\label{sec:meth}

\subsection{Flare search}

A common approach to finding flares is to first remove all 
long-term variability and then to identify any significant
outliers \citep{poszukiwanie_flar2} or to check for any transients 
with enhanced flux and bluer color \citep{poszukiwanie_flar1}.
In this case, the amplitude of variability caused by starspots
is constantly changing (due to the starspot evolution) and
higher than the flare amplitude (as can
be seen in Fig. \ref{rotuj}, $\mathrm{HJD} - 2\,400\,000 = 6850$).
In this study we used the OGLE catalogs published by 
\citet{ogle_rot} and \citet{uzupel} which 
consists of lightcurves of 18443 spotted stars with 4442 measurement points on average
over around 12 years of observations.
Combined with the sparse measurements 
in \textit{V}-band, 
we adopted the following methodology to search for flaring events.
\begin{enumerate}
    \item Divide each data lightcurve into the observing seasons. Here we are
also assuming that the amplitude of rotation variability does not change significantly
during one observing season.
    \item Calculate the mean brightness and mean upper amplitude of the lightcurve
defined as a mean difference between the mean brightness and all the
points brighter than the mean.
    \item Identify an event as a flare candidate if the consecutive three points are brighter 
than the mean upper amplitude of the lightcurve and if 
two consecutive points are
separated by no more than 1 day. Longer cadence allows detection 
of longer events only and such events
have brown dwarf lenses, not free-floating planet lenses \citep{exo}.
\end{enumerate}

Next, we compared our findings
with \citet{ogle_rot} results. They recognized 79 flares but used a different approach.
In the first step they searched for outliers deviating by 
$-4\sigma$ from the mean brightness and found 3582 stars as 
candidates for flaring events. Then they visually checked 
all the pre-selected light curves and also looked for asymmetry
between the rising and decaying branch.
25 stars on their list were not recognized by us. 
We re-examined the OGLE data for these stars.
Individual analysis revealed 10 confirmed
flares. 
For the remaining 15 flares we asked the authors of 
\citet{ogle_rot} and \citet{uzupel} and found that those 
flares have very sparse data samples -- usually no more
than 3 measuring points. 
Nevertheless, our methodology identified 843 flare candidates 
on 532 stars (150 stars with more than 1 flare candidate).

Next, we inspected these flare candidates visually and classified
144 stars as showing 
stellar flare phenomena (totaling 176 flares).
Interestingly, one of the events (OGLE-BLG-ROT-011677)
shows a long duration (50 days) and symmetric lightcurve, hence, it
is most likely a microlensing event but was incorrectly classified as a flare by \citet{ogle_rot}.

\subsection{Microlensing model}

For each event we fitted the microlensing model with the 
finite source effect \citep{Lee_2009} using the \texttt{MulensModel} package \citep{mulens}.
The fitting was done with the \texttt{emcee} algorithm \citep{emcee_article} with 10000 steps with burn-in of
4000 and 16 walkers
for each curve. 

\subsection{Flare models}

Stellar flares differ from the microlensing effect, because of the asymmetry in their lightcurve.
We checked that only 
$4.4 \%$ of flares found by \citet{tessflary} 
have equal rise and decay timescales.
Hence, we used two models to verify whether our 
events can be robustly distinguished
from stellar flare 
phenomena.

\subsubsection{Davenport flare model}

The first flare model used in our fitting is based on \citet{davenport_article}. 
The three main parameters are: $A$ -- the amplitude, $t_0$ -- flare peak time, and 
$t_{1/2}$ -- scale time or full time width at half the
maximum flux. 
Transforming $t$ to $\frac{t-t_0}{t_{1/2}}$ the Davenport flare model can be
described 
with two equations, for $t<0$:
\begin{equation}
    F_{\mathrm{rise}} = 1+A(1+1.941t-0.175t^2
    -2.246t^3-1.125t^4)
\end{equation}
and for $t>0$:
\begin{equation}
    F_{\mathrm{decay}} = 1+A(0.6890\exp(-1.600t) + 0.3030 \exp(-0.2783t)).
\end{equation}
We added 1 to the above equations to include the source star
baseline brightness. 
This way the parameter $A$ includes also the ratio of the 
source star to the baseline flux. 
Hence, the flare lightcurve follows the equation:
\begin{equation}
    m(t) = m_0 -2.5 \log(F_{\mathrm{Davenport}}(t, t_{1/2}, t_0, A))
\end{equation}
where $m_0$ is the baseline magnitude.

\subsubsection{Pitkin flare model}

The second flare model used in our fitting is based on \citet{pitkin_article}. 
The four main parameters are: $A$ -- amplitude at the flare peak, $T_0$ -- epoch of flare peak,
$\tau_{\mathrm{g}}$ -- standard deviation of the Gaussian rise and $\tau_{\mathrm{e}}$ -- exponential decay time constant.
With these parameters the Pitkin flare model can be described 
with two equations, for $t<T_0$:
\begin{equation}
    F_{\mathrm{rise}} = 1+A \exp  \left( -\frac{(t-T_0)^2}{2 \tau_{\mathrm{g}}^2}  \right)
\end{equation}
and for $t>T_0$:
\begin{equation}
    F_{\mathrm{decay}} = 1+A \exp \left(-\frac{t-T_0}{\tau_{\mathrm{e}}} \right).
\end{equation}
This way the parameter $A$ includes also the ratio of the 
source star to the baseline flux. 
Hence, the flare lightcurve follows the equation:
\begin{equation}
    m(t) = m_0 -2.5 \log(F_{\mathrm{Pitkin}}(t, \tau_{\mathrm{g}}, \tau_{\mathrm{e}}, T_0, A))
\end{equation}
where $m_0$ is the baseline magnitude.

\subsubsection{Flare fitting}

We sampled the posterior probability distribution of the model parameters,
$p(\theta \mid m, t, \sigma) \propto p(m \mid t, \sigma, \theta)\,p(\theta)$,
where
$p(\theta)$ stands for the prior distribution 
and the log-likelihood function
is given by:

\begin{equation}
    \ln p(m \mid t, \sigma, \theta) = -\frac{1}{2} \sum_n \left( \frac{(m_{\mathrm{model}}(\theta;t_n) - m_{n})^2}{\sigma_n^2} + \ln (2 \pi \sigma_n^2)\right)
\end{equation}
where $\theta$ is the vector of model parameters and
$\sigma^2$ is the variance. 
Each flare event was fitted using the \texttt{emcee} Python package 
\citep{emcee_article} with 32 walkers and 10000 steps with burn-in of
4000.

\section{Results}\label{sec:results}

For our further analysis we selected the events that had lower $\chi^2/\mathrm{dof}$ 
(dof - degrees of freedom)
statistics for the microlensing model than the flare models. We found
57 events that were better described by microlensing model than Davenport or 
Pitkin flare models. After visual inspection we divided those events into four groups:

\begin{itemize}
    \item 26 one-sided flares, in those flares the photometric 
    datapoints were gathered only on the rising or decaying flare 
    side, hence, it is not possible to examine their symmetry
    (Fig. \ref{fig:onesided}),
    \item 8 flares with not high enough photometric sampling, their low 
    number of gathered datapoints are not sufficient for proper 
    flare shape recognition
    (Fig. \ref{fig:low}),
    \item 16 flares with too high variations from smooth microlensing model,
    we also classified into the same category events with a shape far from a symmetric 
    microlensing model. Although
    these events yielded a lower $\chi^2/\mathrm{dof}$ value for 
    the microlensing model than 
    for the stellar flare 
    models, none of the models
    accurately represent the lightcurve
    (Fig. \ref{fig:unstable}),
    \item 7 flares with good enough microlensing fit and very high symmetry, 
    they had none of the features 
    explained in the previous groups, hence, we believe that they could be 
    misclassified as a short-timescale microlensing events. 
    On these events we put extra attention to find their
    best fitted parameters by running additional fits.
    Their best $\chi^2/
    \mathrm{dof}$ statistics and fitted parameters are presented in Tables~\ref{tab:davenport_models},
    \ref{tab:pitkin_models}, and 
    \ref{tab:micro_models} and their fits are presented in the 
    Appendix \ref{sec:fit}. Only those events are used in the frequency 
    calculation in Sect. \ref{sec:frequency}. Worthy noticing 
    is the very high $\chi^2/\mathrm{dof}$ of event 
    OGLE-BLG-ROT-009151, because of the baseline
    fluctuations far from the event 
    (Fig. \ref{fig:OGLE-BLG-ROT-009151}).
\end{itemize}

\begin{figure}
    \centering
    \includegraphics[width=0.99\linewidth]{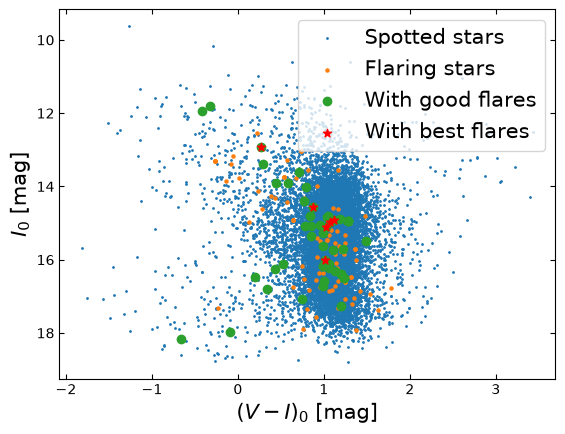}
    \caption{Extinction-corrected
    color - magnitude diagram using the 
    extinction
    data of \citet{nataf13}. One star 
    with the best flare is missing because of lacking data.}
    \label{fig:CMD}
\end{figure}

\begin{figure}
    \centering
    \includegraphics[width=0.99\linewidth]{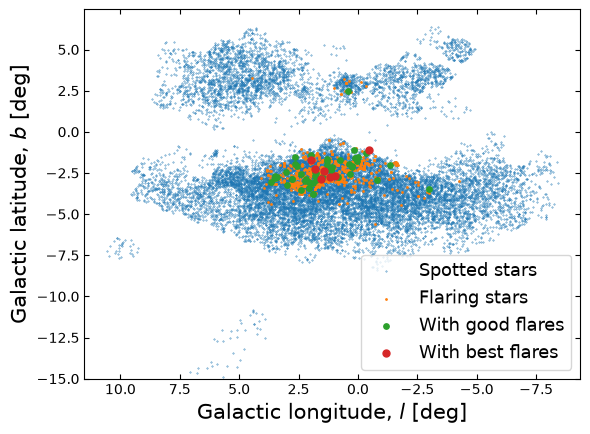}
    \caption{Distribution of flaring stars toward the Galactic Bulge.}
    \label{fig:map}
\end{figure}

\begin{figure}
    \centering
    \includegraphics[width=0.99\linewidth]{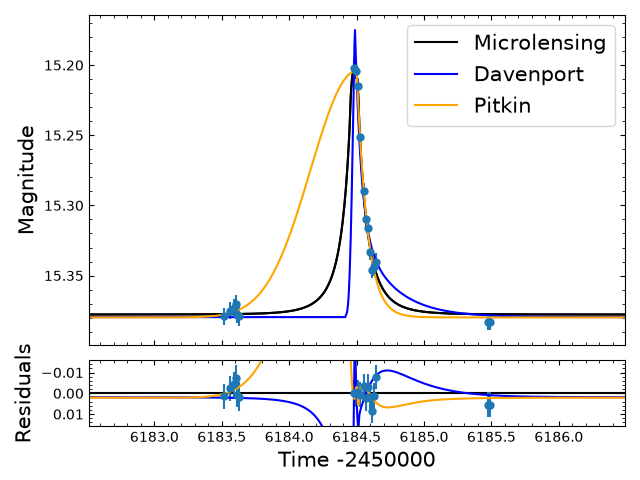}
    \caption{Example one-sided flare 
    (OGLE-BLG-ROT-007254). Top panel: OGLE $I$-band photometry (points with error bars) together with the best-fit finite-source point-lens microlensing model (black line), the Davenport flare model (blue line), and the Pitkin flare model (orange line). Bottom panel: residuals relative to the microlensing model, showing the data minus the microlensing model (points) and the differences between the flare models and the microlensing model (blue and orange lines).}
    \label{fig:onesided}
\end{figure}

\begin{figure}
    \centering
    \includegraphics[width=0.99\linewidth]{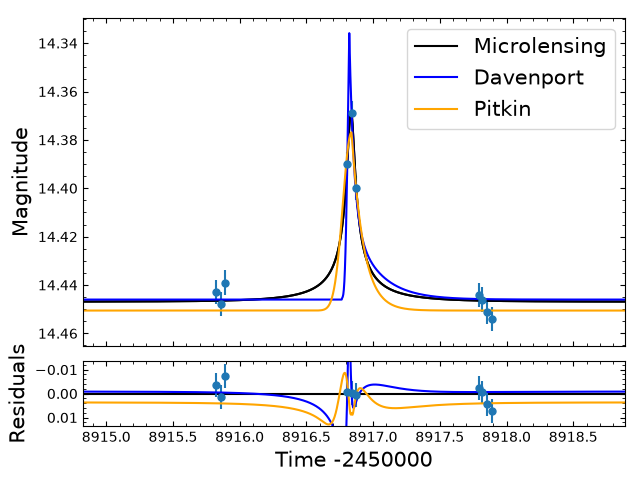}
    \caption{Same as Fig.~\ref{fig:onesided}, but for an example flare with poor sampling
    (OGLE-BLG-ROT-008455).}
    \label{fig:low}
\end{figure}

\begin{figure}
    \centering
    \includegraphics[width=0.99\linewidth]{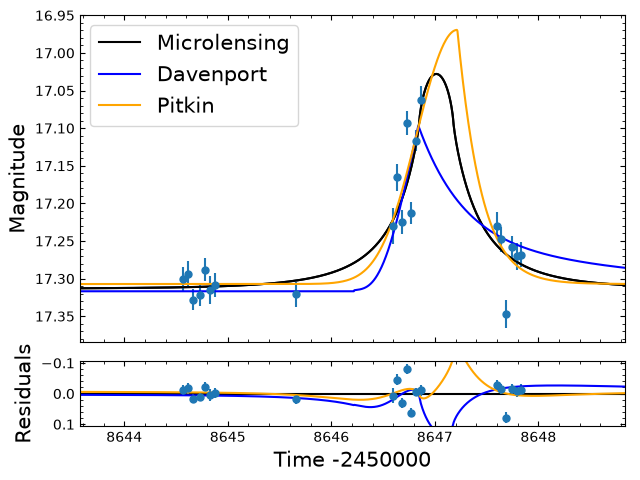}
    \caption{Same as Fig.~\ref{fig:onesided}, but for an example flare with too 
    large residuals for a microlensing model
    (OGLE-BLG-ROT-007739).}
    \label{fig:unstable}
\end{figure}

For these 57 good and 
7 the best flares in mimicking microlensing we 
show their extinction-corrected
color-magnitude diagram in Fig. \ref{fig:CMD} 
and their galactic distribution in Fig. 
\ref{fig:map}. As can be seen
majority of the flaring stars are giants.

\begin{table*}
\caption{Davenport fit of stellar flares with better microlensing model fit.}
\label{tab:davenport_models}
\centering
\renewcommand{\arraystretch}{1.25}
\begin{tabular}{l c c c c c}
\hline\hline
Source star & $A$ & $T_0$ & $t_{1/2}$ & $m_0$ & $\chi^2/\mathrm{dof}$ \\
 & & ($\mathrm{HJD} - 2\,450\,000$) & (d) & (mag) & \\
\hline
OGLE-BLG-ROT-003955 & $0.223^{+0.027}_{-0.025}$ & $6167.636^{+0.004}_{-0.009}$ & $0.057^{+0.698}_{-0.011}$ & $17.006^{+0.006}_{-0.033}$ & $3.265$ \\
OGLE-BLG-ROT-008061 & $0.115^{+0.003}_{-0.004}$ & $7632.545^{+0.002}_{-0.002}$ & $0.149^{+0.011}_{-0.009}$ & $14.960^{+0.001}_{-0.001}$ & $4.687$ \\
OGLE-BLG-ROT-008941 & $0.208^{+0.007}_{-0.007}$ & $6830.692^{+0.005}_{-0.005}$ & $0.343^{+0.031}_{-0.029}$ & $17.421^{+0.005}_{-0.005}$ & $1.874$ \\
OGLE-BLG-ROT-008974 & $0.199^{+0.003}_{-0.003}$ & $5692.755^{+0.002}_{-0.002}$ & $0.214^{+0.008}_{-0.009}$ & $15.766^{+0.001}_{-0.001}$ & $3.528$ \\
OGLE-BLG-ROT-009151 & $0.482^{+0.006}_{-0.006}$ & $6498.647^{+0.002}_{-0.002}$ & $0.334^{+0.010}_{-0.010}$ & $16.523^{+0.005}_{-0.004}$ & $17.582$ \\
OGLE-BLG-ROT-009437 & $0.071^{+0.011}_{-0.009}$ & $10179.533^{+0.007}_{-0.008}$ & $0.137^{+0.047}_{-0.034}$ & $15.966^{+0.003}_{-0.003}$ & $1.976$ \\
OGLE-BLG-ROT-010299 & $0.236^{+0.009}_{-0.006}$ & $6141.564^{+0.002}_{-0.002}$ & $0.175^{+0.010}_{-0.015}$ & $16.131^{+0.005}_{-0.005}$ & $8.957$ \\
\hline
\end{tabular}
\end{table*}

\begin{table*}
\caption{Pitkin fit of stellar flares with better microlensing model fit.}
\label{tab:pitkin_models}
\centering
\renewcommand{\arraystretch}{1.25}
\begin{tabular}{l c c c c c c}
\hline\hline
Source star & $A$ & $T_0$ & $\tau_{\mathrm{g}}$ & $\tau_{\mathrm{e}}$ & $m_0$ & $\chi^2/\mathrm{dof}$ \\
 & & ($\mathrm{HJD} - 2\,450\,000$) & (d) & (d) & (mag) & \\
\hline
OGLE-BLG-ROT-003955 & $0.205^{+0.025}_{-0.021}$ & $6167.650^{+0.014}_{-0.053}$ & $0.308^{+0.427}_{-0.283}$ & $0.386^{+0.258}_{-0.360}$ & $17.013^{+0.047}_{-0.050}$ & $1.720$ \\
OGLE-BLG-ROT-008061 & $0.088^{+0.002}_{-0.003}$ & $7632.611^{+0.007}_{-0.007}$ & $0.529^{+0.023}_{-0.024}$ & $0.099^{+0.031}_{-0.024}$ & $14.967^{+0.002}_{-0.002}$ & $5.787$ \\
OGLE-BLG-ROT-008941 & $0.181^{+0.007}_{-0.006}$ & $6830.728^{+0.007}_{-0.007}$ & $0.110^{+0.010}_{-0.008}$ & $0.154^{+0.030}_{-0.020}$ & $17.397^{+0.005}_{-0.004}$ & $1.417$ \\
OGLE-BLG-ROT-008974 & $0.183^{+0.003}_{-0.003}$ & $5692.796^{+0.003}_{-0.003}$ & $0.091^{+0.004}_{-0.004}$ & $0.108^{+0.008}_{-0.006}$ & $15.756^{+0.001}_{-0.001}$ & $1.788$ \\
OGLE-BLG-ROT-009151 & $0.439^{+0.006}_{-0.005}$ & $6498.692^{+0.002}_{-0.003}$ & $0.112^{+0.003}_{-0.003}$ & $0.127^{+0.010}_{-0.008}$ & $16.483^{+0.003}_{-0.003}$ & $13.364$ \\
OGLE-BLG-ROT-009437 & $0.055^{+0.009}_{-0.007}$ & $10179.619^{+0.015}_{-0.020}$ & $0.135^{+0.084}_{-0.042}$ & $0.036^{+0.029}_{-0.017}$ & $15.964^{+0.003}_{-0.002}$ & $1.477$ \\
OGLE-BLG-ROT-010299 & $0.207^{+0.006}_{-0.006}$ & $6141.598^{+0.004}_{-0.003}$ & $0.072^{+0.005}_{-0.004}$ & $0.082^{+0.007}_{-0.006}$ & $16.104^{+0.004}_{-0.004}$ & $2.367$ \\
\hline
\end{tabular}
\end{table*}

\begin{table*}
\caption{Microlensing fit of stellar flares with better microlensing model fit.}
\label{tab:micro_models}
\centering
\renewcommand{\arraystretch}{1.25}
\begin{tabular}{l c c c c c c}
\hline\hline
Source star & $f_{\mathrm{s}}$ & $T_0$ & $u_0$ & $t_{\mathrm{E}}$ & $\rho$ & $\chi^2/\mathrm{dof}$ \\
 & & ($\mathrm{HJD} - 2\,450\,000$) & & (d) & & \\
\hline
OGLE-BLG-ROT-003955 & $0.412^{+0.266}_{-0.231}$ & $6167.647^{+0.002}_{-0.002}$ & $0.966^{+0.660}_{-0.653}$ & $0.027^{+0.013}_{-0.007}$ & $1.211^{+0.933}_{-0.706}$ & $1.488$ \\
OGLE-BLG-ROT-008061 & $0.155^{+0.299}_{-0.122}$ & $7632.569^{+0.002}_{-0.002}$ & $1.080^{+1.185}_{-0.875}$ & $0.085^{+0.114}_{-0.027}$ & $1.254^{+1.253}_{-0.866}$ & $2.851$ \\
OGLE-BLG-ROT-008941 & $0.240^{+0.361}_{-0.183}$ & $6830.714^{+0.004}_{-0.004}$ & $0.772^{+0.659}_{-0.526}$ & $0.167^{+0.209}_{-0.055}$ & $0.452^{+0.837}_{-0.365}$ & $1.411$ \\
OGLE-BLG-ROT-008974 & $0.319^{+0.272}_{-0.178}$ & $5692.780^{+0.002}_{-0.002}$ & $0.918^{+0.604}_{-0.407}$ & $0.119^{+0.054}_{-0.029}$ & $0.616^{+0.873}_{-0.456}$ & $1.742$ \\
OGLE-BLG-ROT-009151 & $0.414^{+0.192}_{-0.160}$ & $6498.671^{+0.001}_{-0.001}$ & $0.541^{+0.279}_{-0.181}$ & $0.189^{+0.057}_{-0.039}$ & $0.324^{+0.416}_{-0.225}$ & $11.271$ \\
OGLE-BLG-ROT-009437 & $0.386^{+0.271}_{-0.232}$ & $10179.569^{+0.007}_{-0.007}$ & $1.526^{+1.773}_{-1.131}$ & $0.030^{+0.028}_{-0.012}$ & $3.547^{+1.752}_{-1.908}$ & $1.165$ \\
OGLE-BLG-ROT-010299 & $0.040^{+0.032}_{-0.018}$ & $6141.585^{+0.001}_{-0.002}$ & $0.181^{+0.147}_{-0.087}$ & $0.296^{+0.199}_{-0.097}$ & $0.154^{+0.174}_{-0.112}$ & $1.291$ \\
\hline
\end{tabular}
\end{table*}

\subsection{Frequency}\label{sec:frequency}

Usually the flare frequency is described as a power-law function of energy 
\citep{super-flares, superflare_statistics}.
We measured the flare duration and amplitude instead of energy.
The Pitkin and the Davenport model fits often had non-negligible differences in 
maximum amplification and timescale factors. Also some flares had high symmetry
and good microlensing model fit. For these reasons we model the flare frequency
as a function of duration timescale ($T_{\mathrm{event}}=(1+\rho)t_{\mathrm{E}}$) and amplitude
of the event -- $A$ (which is different from $A$ in flare modeling).
To be consistent with the power-law relation practice, we assume the flare 
occurrence rate as following (similar to the occurrence rate of microlensing
planets --  \citealt{Suzuki_2016_occurance}):

\begin{equation}
    f(A,T_{\mathrm{event}};C,q,s) = \frac{\mathrm{d}^2 N_{\mathrm{fl}}}{\mathrm{d} \log T_{\mathrm{event}} \, \mathrm{d} \log A } = C T_{\mathrm{event}}^q A^s  .
\end{equation}

\begin{figure}
    \centering
    \includegraphics[width=1\linewidth]{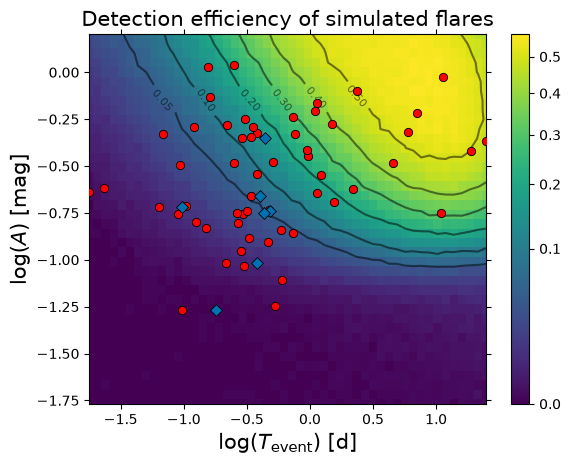}
    \caption{Detection efficiency as a function of flare amplitude and flare
    timescale. Red points mark the flares with better microlensing fitting model
    and blue diamonds mark seven flares that mimic microlensing events best.}
    \label{fig:detection}
\end{figure}

To determine flare occurrence rate we need the detection 
efficiency of the survey.
To do so we injected the flare amplifications to the rotation variable star
data and then applied our flare search algorithm to find them. At this point we used the Davenport model instead of microlensing models with 
finite source effect for the computation time reasons with $t_{1/2}=T_{\mathrm{event}}$. The results are presented 
in Fig. \ref{fig:detection}.

To find the parameters $(C,s,q)$ we sampled the likelihood function:

\begin{equation}
        \mathcal{L} (C,q,s) = e^{-N_{\mathrm{exp}}} \prod_{i=1}^{N_{\mathrm{obs}}} f(A_{i},T_{\mathrm{event,}i};C,q,s)
    S(A_i,T_{\mathrm{event,}i}),
\end{equation}

\begin{equation}\begin{split}
    N_{\mathrm{exp}} = T_{\mathrm{obs}}\iint &f(A,T_{\mathrm{event}};C,q,s) \\
    & S(A,T_{\mathrm{event}}) \, \mathrm{d} \log T_{\mathrm{event}} \, \mathrm{d} \log A ,
\end{split}\end{equation}
where $T_{\mathrm{obs}}$ is the total length of observations, $N_{\mathrm{exp}}$ is the number of
expected detections 
for a given flare occurrence ratio
$f(A,T_{\mathrm{event}};C,q,s)$, with the measured survey detection sensitivity 
$S(A,T_{\mathrm{event}})$ and $N_{\mathrm{obs}}$ is equal to 7 -- the number of flares mimicking the microlensing event.

\begin{figure}
    \centering
    \includegraphics[width=0.99\linewidth]{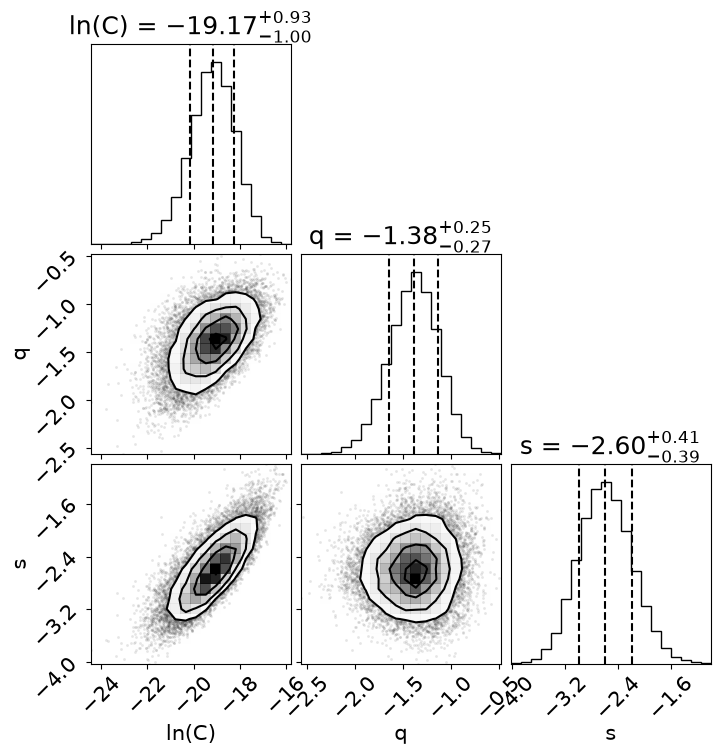}
    \caption{Posterior distribution of flare frequency rate.}
    \label{fig:posterior}
\end{figure}

We obtained posterior distribution of $(C,q,s)$ by using the 
\texttt{emcee} package. As a prior, we used uniform distribution in $\ln(C)$ 
over the
range of (-30, 10) for the normalization constant $C$ and uniform
distribution in the range of (-4.45, 0.45) and (-5.95, 0.45) for $q$ and $s$ 
values respectively. 
The resulting posterior parameters are 
$\ln(C) = -19.17^{+0.93}_{-1.00}$, 
$q = -1.38^{+0.25}_{-0.27}$,
$s = -2.60^{+0.41}_{-0.39}$,
along with the posterior distributions
in Fig. \ref{fig:posterior}. The total number of 
flares in the studied 
range can be calculated as:

\begin{equation}\begin{split}
    N_{\mathrm{tot}} = \int_{\log 0.05}^{\infty} \int_{\log 0.05}^{\infty} f(A,T_{\mathrm{event}};C,q,s) \, \mathrm{d} \log T_{\mathrm{event}} \, \mathrm{d} \log A.
\end{split}\end{equation}
In the above formula, we integrated over the range 
from 1.2 hours (0.05 day) and 0.05
magnitude amplitude to infinity. The result is
$0.0144^{+0.0090}_{-0.0065} $
flares mimicking the 
microlensing event per spotted star per year.

\subsection{Masses}

In this section we estimate what would be the derived masses if the flares
in our sample were misclassified as short-timescale microlensing events.
The radius of the Einstein Ring can be written as \citep{paczynski86}:

\begin{equation}\label{einstein_ring}
    \theta_{\mathrm{E}} = \sqrt{\frac{4G M_{\mathrm{lens}}}{c^2} \frac{d_{\mathrm{source}} - d_{\mathrm{lens}}}{d_{\mathrm{source}} d_{\mathrm{lens}}}} .
\end{equation}

Since we do not know the distance $d_{\mathrm{source}}$ and the angular size $\theta_*$ of the source stars, we assume that the source stars
are from the red clump in the Galactic Bulge 
-- 8.5 kpc away with angular size 
of $\theta_* = 6.3\,\mu\mathrm{as}$ -- which is the typical source in microlensing events.
Free-floating planets exhibit a finite-source effect which can be used to calculate
the size of the Einstein Ring ($\theta_{\mathrm{E}} = \theta_* / \rho$). 
Transforming 
Eq.~\ref{einstein_ring}, we obtain:

\begin{equation}
    R_{\mathrm{E}} = \theta_{\mathrm{E}} \cdot d_{\mathrm{lens}}
\end{equation}

\begin{equation}
    M_{\mathrm{lens}} = \frac{R_{\mathrm{E}}^2 c^2}{4G d_{\mathrm{lens}} \left(1 - \frac{d_{\mathrm{lens}}}{d_{\mathrm{source}}}\right)}.
\end{equation}

\begin{figure}
    \centering
    \includegraphics[width=0.95\linewidth]{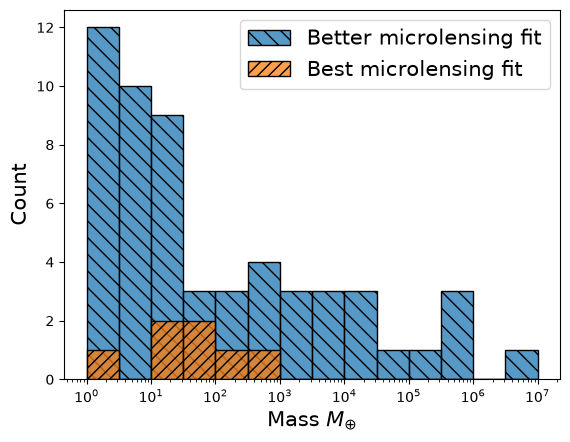}
    \caption{Masses of the flares if they were misclassified
    as microlensing events.}
    \label{fig:masy}
\end{figure}

The distance to the lens usually is determined if the microlensing
event is long enough to exhibit the parallax effect \citep{paralax} or
if the event is observed from two separate observatories \citep{swobodna_masa}.
For our analysis we assume the lens is in the Norma Arm which is
5 kpc away \citep{norma}. For the initial sample of the events with better 
microlensing fit than the flare models the computed masses are presented
in Fig. \ref{fig:masy}.
As can be seen the inferred masses of 
the best fitted flares
are in the range of twice the Earth mass 
to 3 times the Jovian mass.

\section{Summary}\label{sec:summary}

Stellar flares could be a source of false-positive microlensing detections
in the space surveys like the Roman Space Telescope or the Earth 2.0.
The major difference between these two phenomena are smoothness and symmetry.
Flares are mostly very rapid and asymmetric while microlensing events
are smooth and symmetric. Microlensing is also achromatic, while
stellar flares exhibit higher amplitudes in bluer passbands
\citep{kolory_flar}.

In this work, we examined the OGLE collection of rotational variable stars
and found 176 flare events. 57 of them had better microlensing model fit
than the Davenport and the Pitkin flare models. We classified 
seven events as 
potentially deceptively similar to the microlensing phenomena. 
For these
events we estimated the frequency of such misleading events to be $0.0144^{+0.0090}_{-0.0065} $
per year per rotational variable star. Furthermore, we showed that their 
masses could be determined as in the range from
Earth to a few Jovian masses. 

\begin{acknowledgements}
    This work is based on the B.Sc. 
    thesis of M.C. under the 
    supervision of R.P.
    This research was funded in part by the National Science Center, Poland, grant Sonata Bis 2021/42/E/ST9/00038 to RP.
    We would like to thank Patryk Iwanek for sharing data of missing flares and the OGLE team for their effort on their observations
    over past 30 years.
    We also would like to thank William DeRocco for his suggestions on the study, 
    during 26th Microlensing Conference in Heidelberg.
    We acknowledge that we used the Gemini AI for the language and code correctness and efficiency,
    but we take full responsibility for
    this article.
    \\
    
    \textit{Software:} \texttt{MulensModel} \citep{mulens}, \texttt{NumPy} \citep{numpy}, \texttt{Pandas} \citep{pandas}, \texttt{SciPy} 
    \citep{scipy}, \texttt{Matplotlib} \citep{matplotlib}, \texttt{Astropy} \citep{astropy}, \texttt{corner} \citep{corner}, \texttt{emcee} \citep{emcee_article}.
\end{acknowledgements}

\bibliographystyle{bibtex/aa} 
\bibliography{bibtex/biblio}

\onecolumn
\appendix
\section{Best flares and their fits}\label{sec:fit}

\begin{figure}[h]
    \centering
    \includegraphics[width=0.85\hsize]{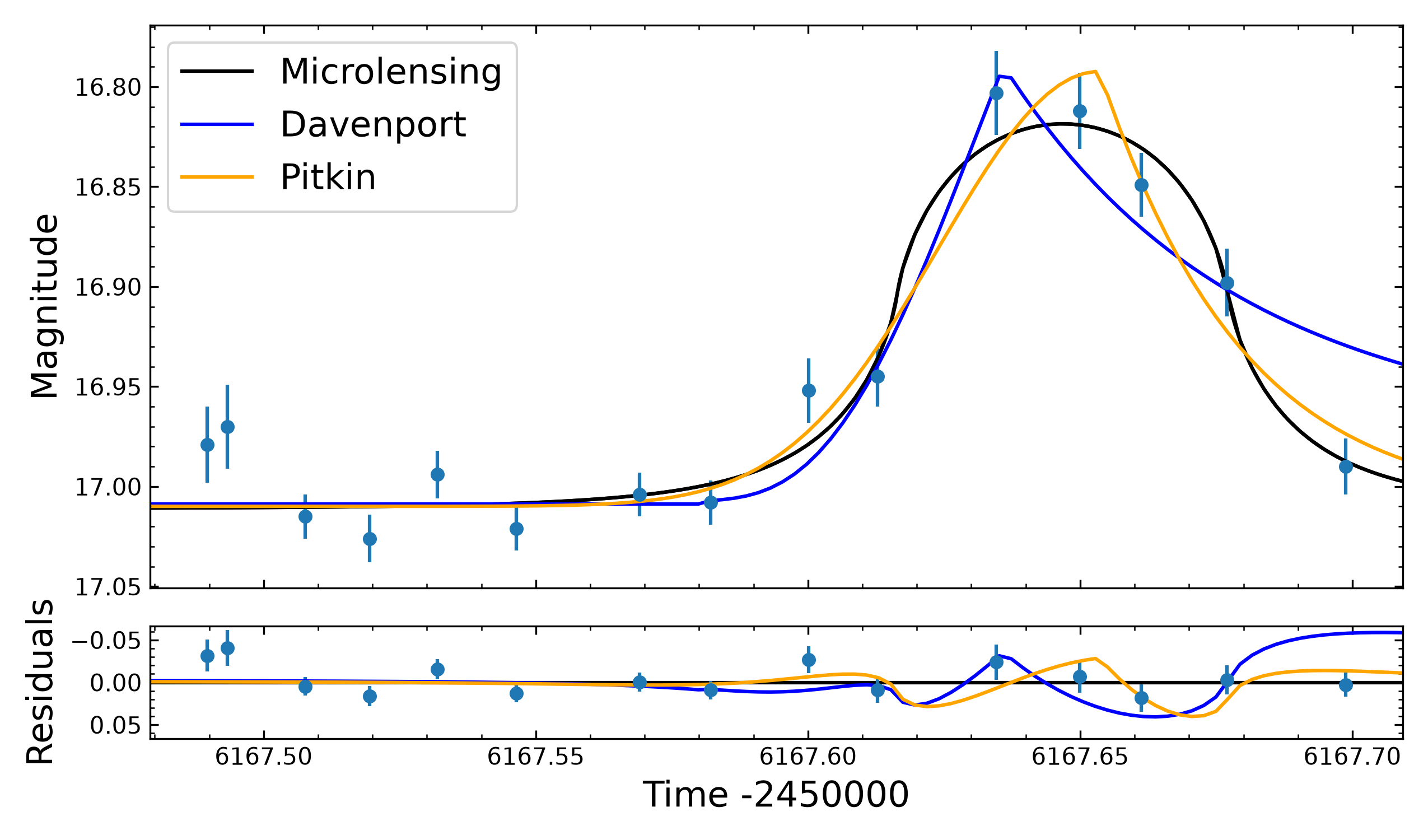}
    \caption{ 
    Microlensing-mimicking flare on OGLE-BLG-ROT-003955. Top panel: OGLE $I$-band photometry (points with error bars) together with the best-fit finite-source point-lens microlensing model (black line), the Davenport flare model (blue line), and the Pitkin flare model (orange line). Bottom panel: residuals relative to the microlensing model, showing the data minus the microlensing model (points) and the differences between the flare models and the microlensing model (blue and orange lines).}
    \label{fig:OGLE-BLG-ROT-003955}
\end{figure}

\begin{figure}[h]
    \centering
    \includegraphics[width=0.85\hsize]{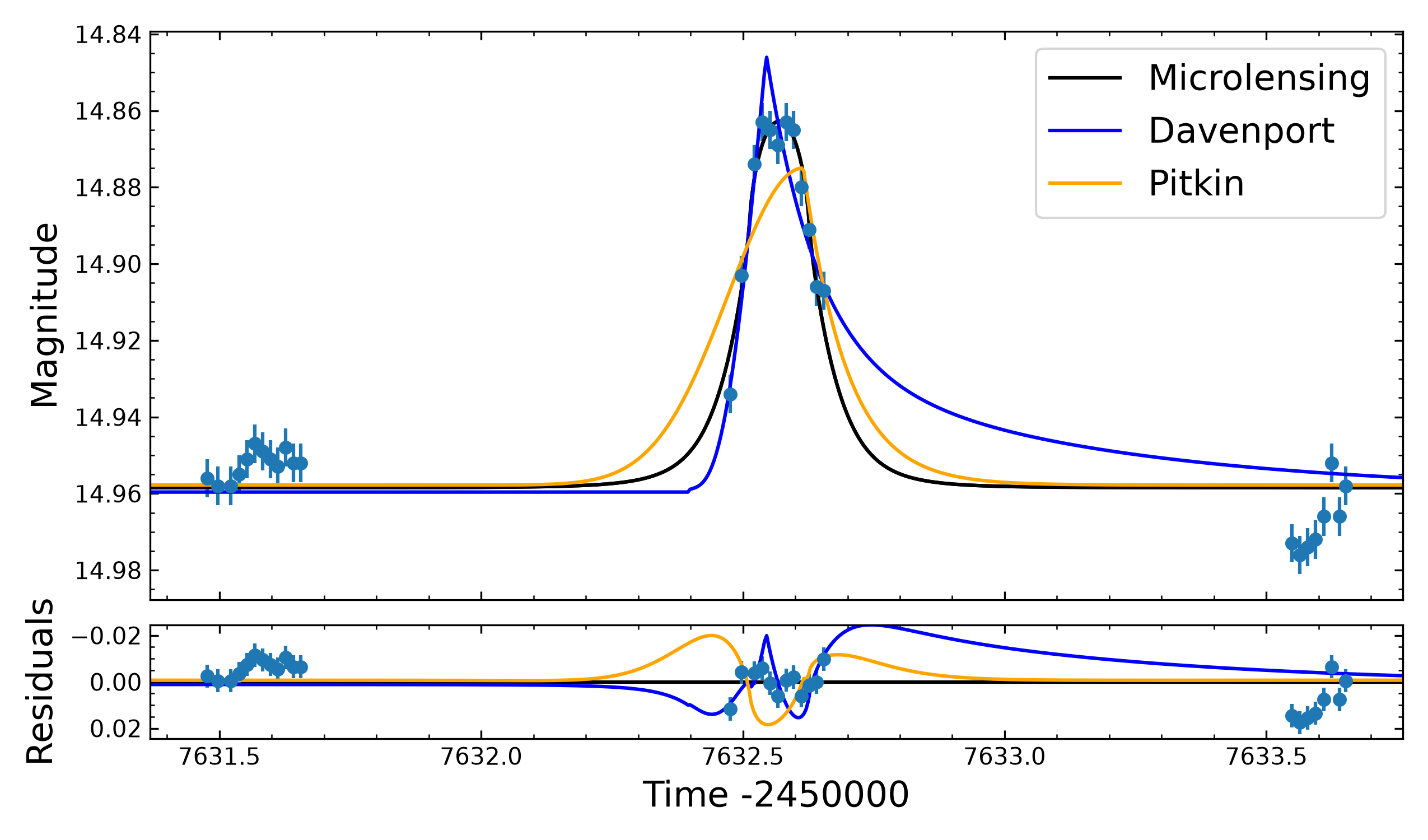}
    \caption{Same as Fig.~\ref{fig:OGLE-BLG-ROT-003955}, but for OGLE-BLG-ROT-008061.}
    \label{fig:OGLE-BLG-ROT-008061}
\end{figure}

\begin{figure}[h]
    \centering
    \includegraphics[width=0.85\hsize]{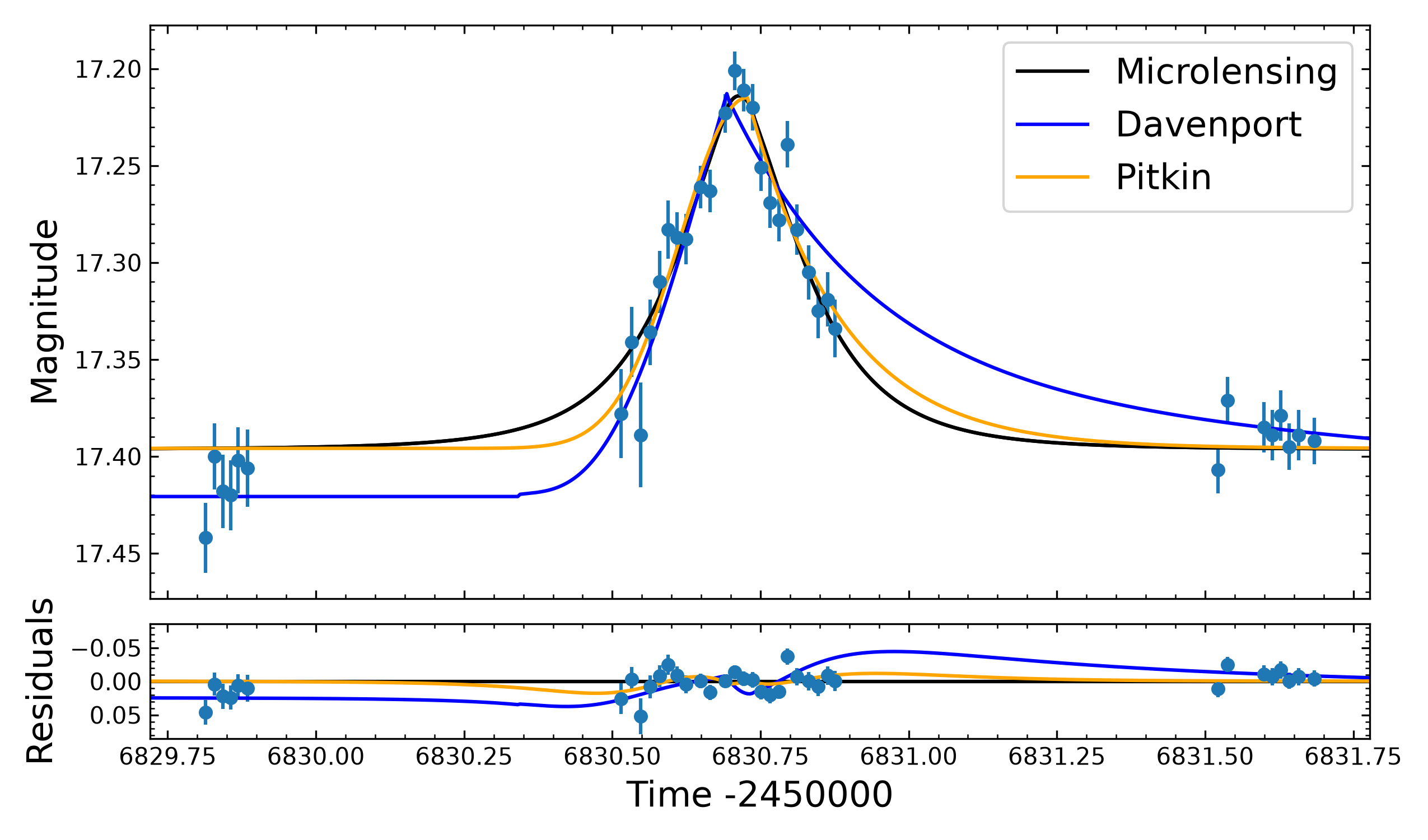}
    \caption{Same as Fig.~\ref{fig:OGLE-BLG-ROT-003955}, but for OGLE-BLG-ROT-008941.}
    \label{fig:OGLE-BLG-ROT-008941}
\end{figure}

\begin{figure}[h]
    \centering
    \includegraphics[width=0.85\hsize]{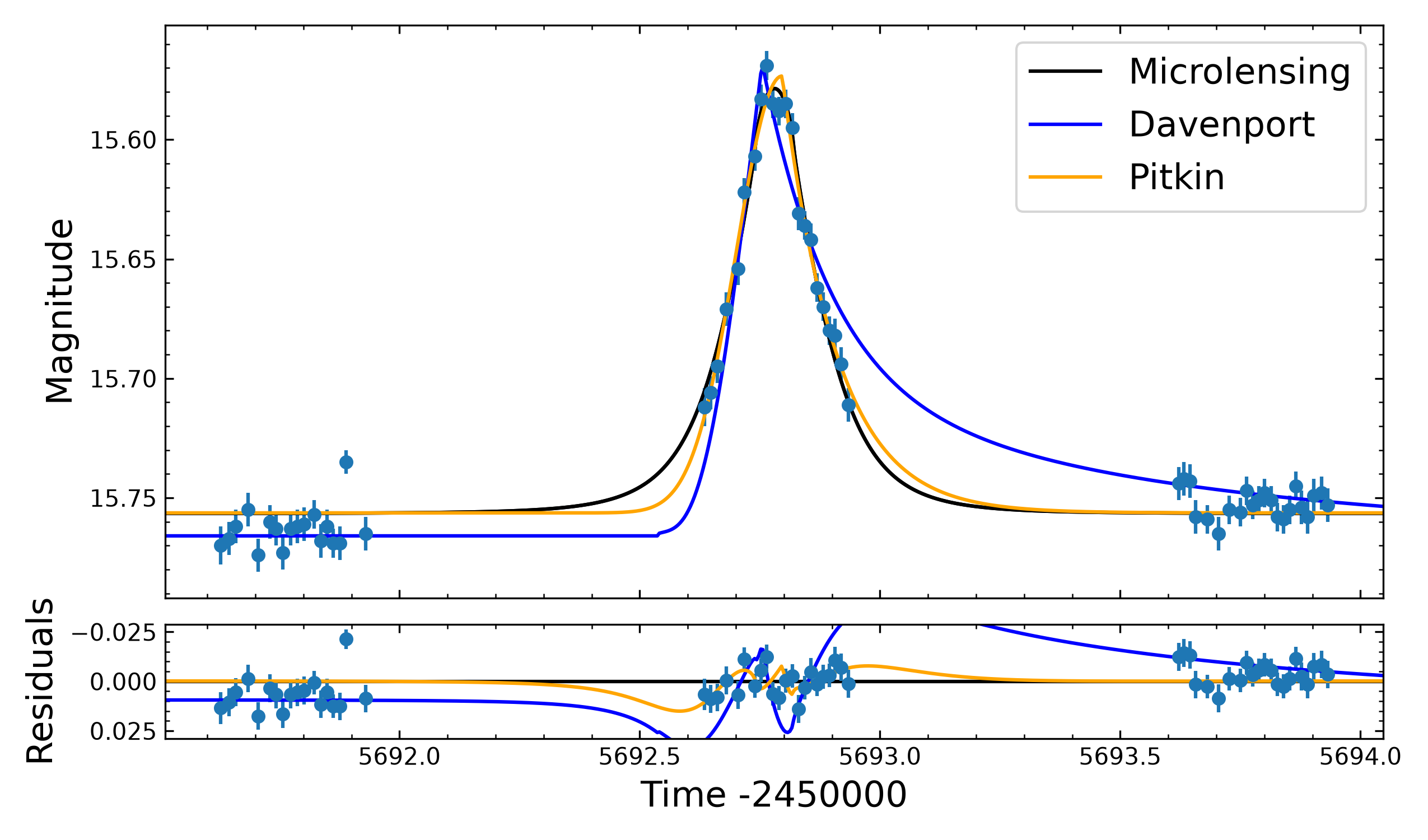}
    \caption{Same as Fig.~\ref{fig:OGLE-BLG-ROT-003955}, but for OGLE-BLG-ROT-008974.}
    \label{fig:OGLE-BLG-ROT-008974}
\end{figure}

\begin{figure}[h]
    \centering
    \includegraphics[width=0.85\hsize]{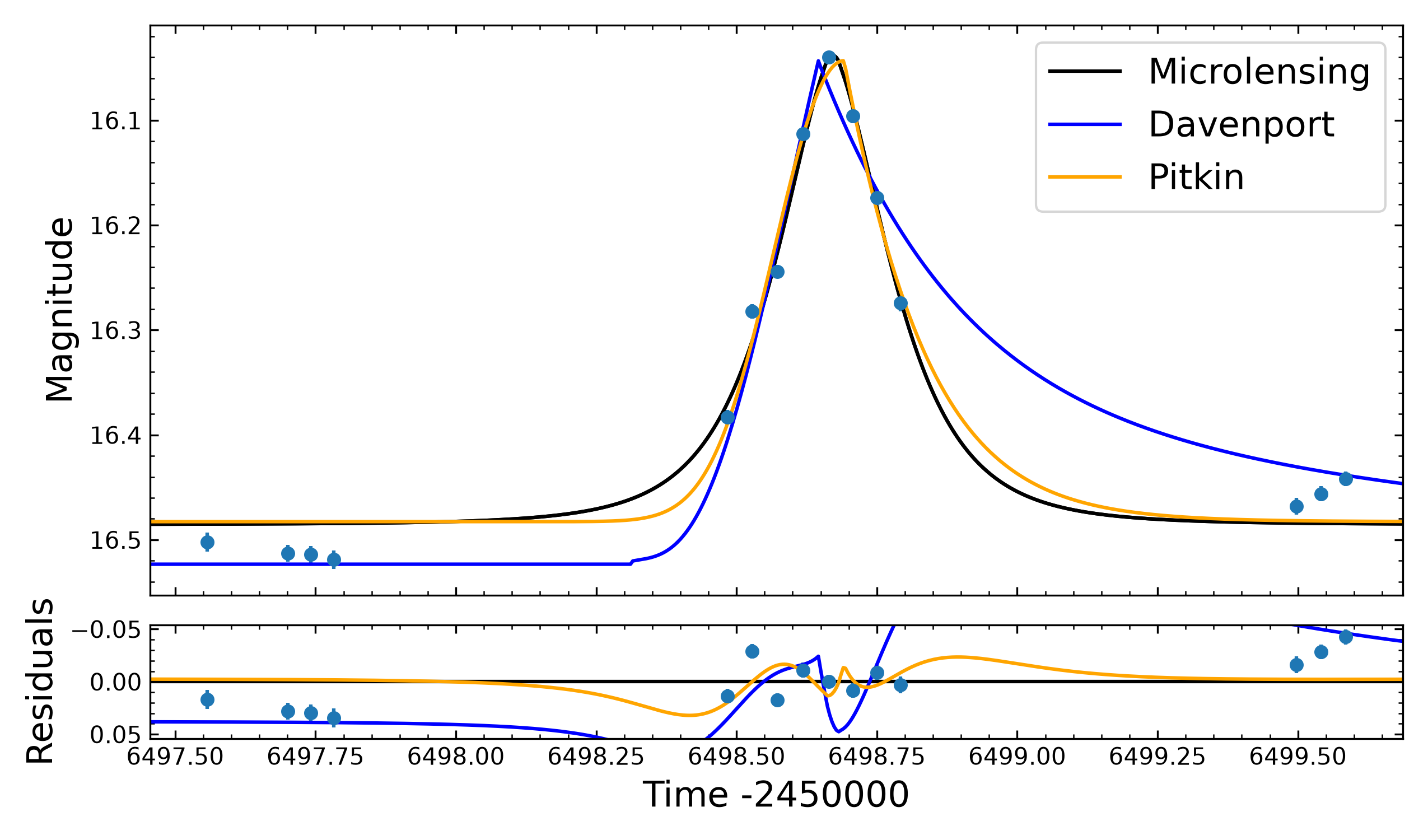}
    \caption{Same as Fig.~\ref{fig:OGLE-BLG-ROT-003955}, but for OGLE-BLG-ROT-009151.}
    \label{fig:OGLE-BLG-ROT-009151}
\end{figure}

\begin{figure}[h]
    \centering
    \includegraphics[width=0.85\hsize]{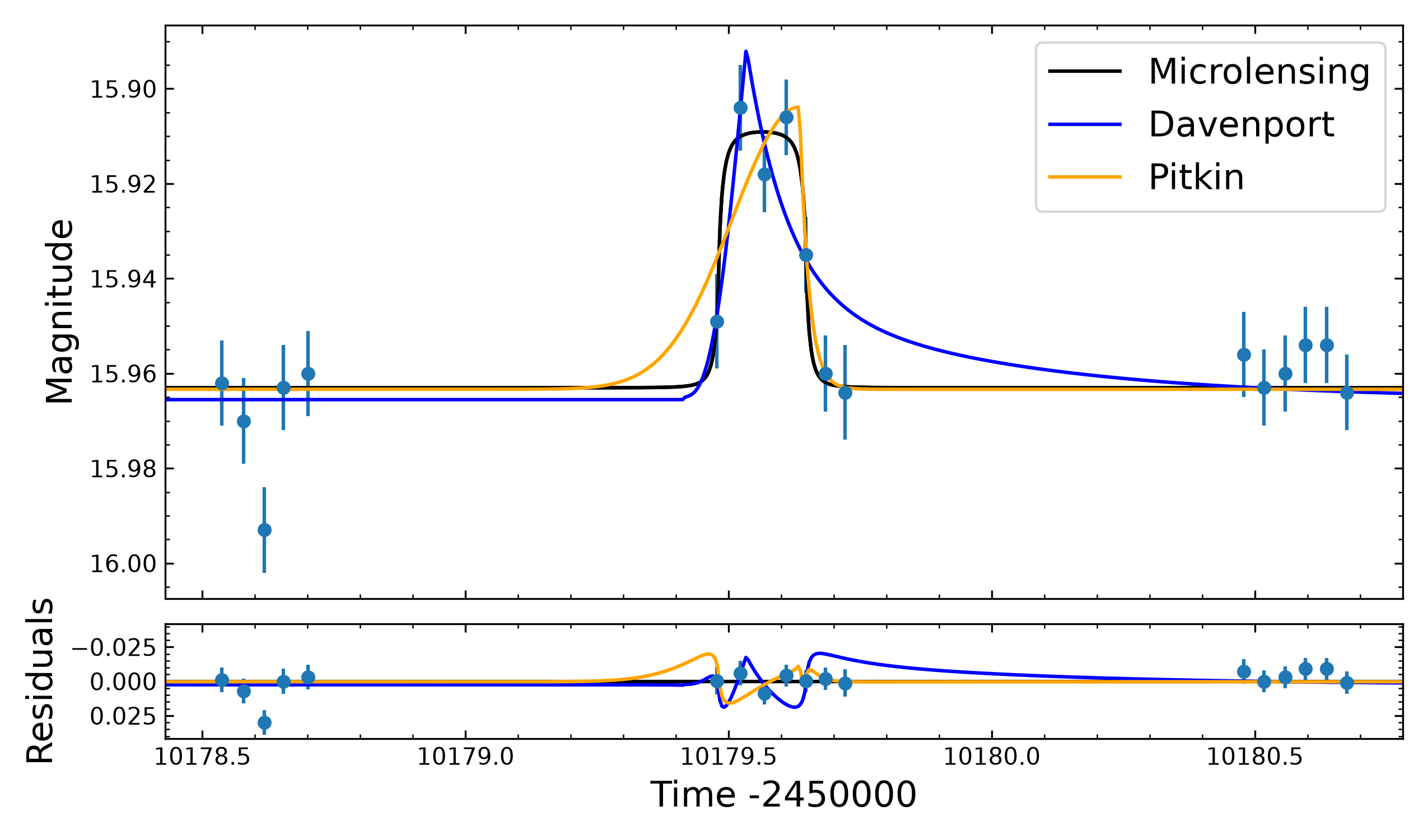}
    \caption{Same as Fig.~\ref{fig:OGLE-BLG-ROT-003955}, but for OGLE-BLG-ROT-009437.}
    \label{fig:OGLE-BLG-ROT-009437}
\end{figure}

\begin{figure}[h]
    \centering
    \includegraphics[width=0.85\hsize]{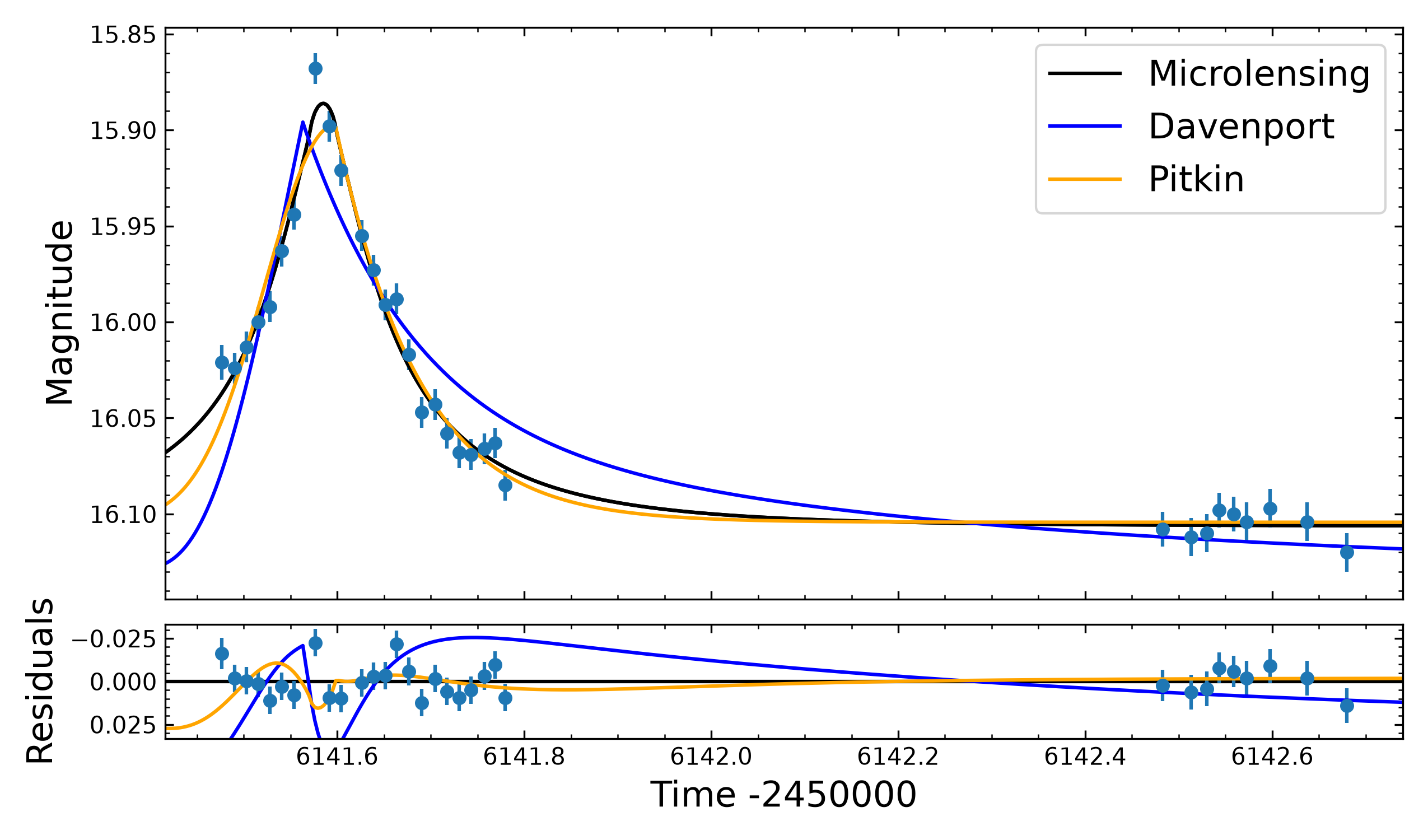}
    \caption{Same as Fig.~\ref{fig:OGLE-BLG-ROT-003955}, but for OGLE-BLG-ROT-010299.}
    \label{fig:OGLE-BLG-ROT-010299}
\end{figure}

\end{document}